\documentclass[journal=apchd5,manuscript=article]{achemso}
\usepackage[utf8]{inputenc}
\usepackage{chemformula} 
\usepackage[T1]{fontenc} 
\usepackage{orcidlink}
\usepackage{booktabs}
\usepackage{hyperref}
\usepackage{comment}
\usepackage{booktabs}
\usepackage{tabularx}
\usepackage{caption}
\usepackage{multicol}
\usepackage{pdfpages}
\usepackage{pgffor}
\makeatletter
\AtBeginDocument{\let\LS@rot\@undefined}
\makeatother

\author{Domenico Corona \orcidlink{/0000-0001-9053-9744}}
\affiliation{Institut für Festk\"orpertheorie und -Optik, Friedrich-Schiller-Universit\"at Jena, 07743 Jena, Germany}
\alsoaffiliation{European Theoretical Spectroscopy Facility (ETSF)}
\author{Michael Seifert\orcidlink{0000-0002-4397-0125}}
\affiliation{Institut für Festk\"orpertheorie und -Optik, Friedrich-Schiller-Universit\"at Jena, 07743 Jena, Germany}
\alsoaffiliation{Institut für Anorganische und Analytische Chemie, Friedrich-Schiller-Universit\"at Jena, 07743 Jena}
\alsoaffiliation{European Theoretical Spectroscopy Facility (ETSF)}
\author{Caterina Cocchi\orcidlink{0000-0002-9243-9461}}
\affiliation{Institut für Festk\"orpertheorie und -Optik, Friedrich-Schiller-Universit\"at Jena, 07743 Jena, Germany}
\email{caterina.cocchi@uni-jena.de}
\alsoaffiliation{Abbe Center of Photonics, Friedrich-Schiller-Universit\"at Jena, 07745 Jena, Germany}

\title{Harvesting Epsilon-Near-Zero Hyperbolicity of Anisotropic Crystals at Extreme Ultraviolet Frequencies}

\begin{document}

\begin{tocentry}
\centering
\includegraphics[scale=1.12]{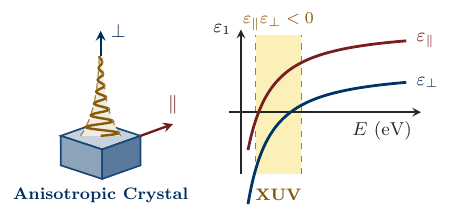}
\end{tocentry}

\newpage
\begin{abstract}
Harvesting natural hyperbolic dispersion in the extreme ultraviolet (XUV) region ($15\text{--}25\text{ eV}$) presents formidable challenges due to extreme epsilon-near-zero compression and strong interband absorption tails. Here, we introduce a generalized Lyddane-Sachs-Teller framework to extract and decode XUV hyperbolicity in anisotropic bulk semiconductors simulated from quantum-mechanical first-principles methods. Taking orthorhombic GeSe and layered $\beta$-CuI as prototypical platforms, we uncover a fundamental electrodynamic performance bifurcation: while GeSe, characterized by a narrow hyperbolic window of 0.14~eV, acts as an ultra-sharp reactive screen, $\beta$-CuI sustains a broadband hyperbolic conduit over 1.3~eV with an overall capacity more than 15 times larger. We demonstrate that sub-unity background screening serves as the primary microscopic criterion for suppressing bound-electron restoring forces. Furthermore, we establish a universal topological threshold proving that natural XUV hyperbolic modes act as atomic-scale near-field energy concentrators,  providing a quantitative and predictive foundation for sub-diffraction optics and nanophotonics.
\end{abstract}

\newpage
\section{Introduction}
The discovery of natural hyperbolic materials~\cite{korz+15oe,zhou+19oe,choi+26ome} has fundamentally reshaped the field of nanophotonics~\cite{mole-jaco19pra,hu+26nrm}. The coexistence of spectral windows with metallic and dielectric behavior along orthogonal crystalline directions of a single anisotropic compound offers the unprecedented opportunity to manipulate light propagation with atomistic precision, exploiting mechanical and chemical degrees of freedom as knobs to tune the interaction of matter with electromagnetic radiation~\cite{hu+26nrm}. Tetradymites~\cite{essl+14acsph,tale+16nano,ling+21commat}, transition-metal oxides~\cite{john+22np,shen+22optl,kang+26natcom} and chalcogenides~\cite{cord+19nano,pare+26small,pare+26nl}, as well as anisotropic nitrides~\cite{shah+18acsph}, carbides~\cite{calz+22natcom}, and organic semiconductors~\cite{lee+19acsph,thom+25prl}, have pioneered this emergent field, offering robust and tunable hyperbolic windows across the near-infrared to the visible region. 

Growing interest in materials resonating at extreme ultraviolet (XUV) frequencies has reshaped the field, enabling extreme-resolution photolithography, sub-diffraction imaging and hyperlensing~\cite{noos-ahma26mt,ossi+23sci}, nonlinear optics~\cite{jans+19optl}, and compact, on-chip quantum light sources~\cite{shek+18optica,naul+26cm}. However, working in the XUV regime poses challenges related to the ultrashort wavelengths involved. Building artificial metamaterials becomes prohibitive due to the scale of nanofabrication and tolerance to interface roughness issues~\cite{ossi+23sci,lam+26arxiv}. In natural hyperbolic materials, the main obstacle resides in accurately probing permittivities in the 15--30~eV window. In this spectral region, where plasma frequencies overlap with the high-energy tail of interband transitions~\cite{coro-cocc26arxiv}, the real part of the dielectric function falls below unity, supporting fast, sub-diffractive polariton propagation~\cite{ferr+25lsa}. However, due to the lack of strong spectral signatures and the experimental hurdles of detecting subtle XUV features~\cite{fuch13rsi,wang+13ao}, this regime is often considered ``electromagnetic void''.

\textit{Ab initio} methods represent a fruitful avenue to go beyond empirical tabulated values of optical constants~\cite{wern+09jpcrd,wies+25ami}, resolving polarization-dependent dielectric channels of hyperbolic materials in the visible region~\cite{gjer+17natcom,edal+20prm,jia+22ns,choi+26natcom}. However, in the XUV window, where the dielectric response approaches epsilon-near-zero (ENZ) compression, visual inspection and standard numerical processing routines are no longer sufficient to discern the boundaries of hyperbolic windows. This subtle behavior requires an appropriate theoretical framework that identifies and enhances the singularities hidden in full datasets.

In this work, we introduce a closed analytical model to decipher ENZ XUV hyperbolicity in anisotropic bulk semiconductors. Taking orthorhombic GeSe and layered $\beta$-CuI~\cite{saku88jpsj} as prototypical material platforms, we extend the Lyddane-Sachs-Teller (LST) formalism~\cite{lydd+41pr} beyond its conventional lattice-vibrational boundaries~\cite{fox10book}, proposing a linear framework that quantifies dynamical anisotropy as the necessary condition for hyperbolic dispersion. After filtering only positive derivatives in the real part across the ENZ interval, we linearize the dielectric tensor and introduce a comprehensive set of descriptors capturing structural anisotropy, dissipation, near-field coupling, and wave propagation. Through this analysis, we identify a baseline relation for polariton propagation in the XUV regime, ruled by a universal topological threshold between structural rigidity and dissipation, proving that at these frequencies the sub-diffraction-limit wave acts as a near-field concentrator. Validated against \textit{ab initio} data, this analytical metric enhances singularities in the ENZ regime, providing a powerful tool to uncover and analyze hyperbolic XUV plasmon-polaritons in anisotropic crystals. 

\section{Systems and Computational Methods}\label{sec:systems}
Orthorhombic GeSe crystallizes in the layered $Pnma$ space group (No.~62) with a puckered atomic sheet geometry that breaks cubic symmetry and induces triaxial anisotropy across all three principal axes ($x, y, z$)~\cite{eyma-otto77prb,maki-alba07jpcm,gome-carv15prb}. Belonging to the family of layered group-IV monochalcogenides, GeSe has emerged as a prototypical platform for anisotropic optoelectronics and polarization-sensitive photonics~\cite{shi+15nl,guo+24aom}, owing to its robust ambient stability, van der Waals exfoliability, and highly directional interband optical transitions~\cite{xia+19nrp}. Historically, group-IV monochalcogenides were thought to undergo a total collapse of optical anisotropy in the extreme ultraviolet (XUV) regime near their bulk plasmon resonance ($\sim$18--20~eV)~\cite{veng-buec75pssb,eyma-otto77prb}. We recently demonstrated from first principles that this high-energy isotropization is an electrodynamic illusion driven by extreme ENZ compression~~\cite{coro-cocc26arxiv}. While optical transitions targeting delocalized continuum states erase macroscopic polarization contrast, initial-state orbital memory, governed by the localized Se-$4p$ and Ge-$4s$ valence manifolds, preserves an underlying directional splitting of the bulk plasma frequencies~\cite{coro-cocc26arxiv}. Compared to its lighter analogue GeS, the higher ionic polarizability of Se-$4p$ orbitals expands the ENZ root splitting of GeSe to $\sim 200$~meV~\cite{coro-cocc26arxiv}, establishing this material as an optimal triaxial benchmark for high-energy natural hyperbolicity.

Layered $\beta$-CuI is a high-temperature cuprous iodide polytype that crystallizes in the $P3m1$ space group (No. 156)~\cite{saku88jpsj}. While the more established room-temperature zincblende $\gamma$-phase is widely studied as a $p$-type transparent conducting material,~\cite{Grundmann_2013,Krueger_2018} offering large hole mobility~\cite{Yang_2016} and intrinsic Cu-vacancy doping~\cite{Jaschik_2019,Grauzinyte_2019}, $\beta$-CuI represents an attractive alternative thanks to its peculiar layered structure~\cite{Seifert_2021}, recently synthesized as free-standing monolayer on top of graphene~\cite{Kaiser_2026}. Characterized by closed-shell $d^{10}$ $\mathrm{Cu}^+$ cations in hexagonal layers, $\beta$-CuI exhibits high ionic mobility~\cite{Keen_1995}, combining a wide band gap with low hole effective masses~\cite{Seifert_2021}. In contrast to the triaxial response of GeSe, $\beta$-CuI possesses uniaxial optical symmetry along the normal ($\parallel \equiv \{x,y\}, \perp \equiv z$) and anomalous ($\parallel \equiv \{x,z\} = \{y,z\}, \perp \equiv x = y$) directions.

All \textit{ab initio} calculations presented in this work are obtained in the framework of density functional theory (DFT)~\cite{hohe-kohn64pr,kohn-sham65pr}. For orthorhombic GeSe, electronic ground-state and optical properties were calculated using the plane-wave pseudopotential code \texttt{Quantum ESPRESSO}~\cite{gian+17jpcm}. Exchange-correlation effects were treated using the Perdew-Burke-Ernzerhof functional revised for solids (PBEsol)~\cite{pbesol} in combination with Grimme's D3 semi-empirical dispersion correction scheme~\cite{grimmeD3}. Initial structural parameters were taken from the Materials Project database~\cite{jain2013commentary} (\texttt{mp-700}) and fully relaxed preserving orthorhombic symmetry until interatomic forces converged below $10^{-3}$~Ry/bohr on an 8-atom unit cell. The resulting lattice parameters are $a=3.850$~\AA{}, $b=4.341$~\AA{}, and $c=10.790$~\AA{}. Electron-ion interactions were described using norm-conserving pseudopotentials~\cite{hama13prb} generated consistently with PBEsol, incorporating spin-orbit coupling via fully relativistic noncollinear pseudopotentials. Kohn-Sham wave functions were expanded in a plane-wave basis set with a kinetic-energy cutoff of 150~Ry. Self-consistent field calculations used an unshifted $12 \times 10 \times 4$ Monkhorst-Pack $k$-point mesh~\cite{monk-pack76prb} with Marzari-Vanderbilt cold smearing~\cite{marz+99prl} (0.001~Ry width) and an energy convergence threshold of $10^{-9}$~Ry. Frequency-dependent optical dielectric functions were evaluated in the independent-particle approximation (IPA) without local-field effects, sampling 500 Kohn-Sham bands on a $20 \times 20 \times 20$ $k$-mesh across the 0--35~eV photon-energy range (0.1~eV energy resolution), ensuring convergence to $<10$~meV for XUV zero-crossings.

The electronic structure and optical dielectric properties of $\beta$-CuI were calculated using the \texttt{VASP} package~\cite{vasp} within the projector-augmented wave method~\cite{bloe+94prb,kres-joub99prb}, explicitly treating the $\mathrm{Cu}\ (3p, 4s, 3d)$ and $\mathrm{I}\ (5s, 5p)$ shells as valence electrons. Kohn-Sham wave functions were expanded in a plane-wave basis set up to a kinetic-energy cutoff of 640~eV. Structural optimizations were performed on a $\Gamma$-centered $8 \times 8 \times 8$ $k$-point mesh until all interatomic forces converged below $1~\text{meV/\AA}$. The resulting lattice parameters are $a=b=4.065$~\AA{}, and $c=7.276$~\AA{}~\cite{Seifert_2021}. Exchange-correlation effects were described using PBEsol~\cite{pbesol} for relaxation and the global hybrid functional PBE0~\cite{pbe0} for electronic structures and dielectric functions. The latter choice is essential to accurately capture localized Cu-$3d$ states~\cite{Seifert_2021} and reliably reproduce experimental optical dielectric functions in cuprous halides~\cite{Krueger_2018,Seifert_2022} and their alloys~\cite{Krueger_2023}. Dielectric functions were evaluated within the IPA without local-field effects on a $\Gamma$-centered $12 \times 12 \times 12$ $k$-mesh, adopting a Lorentzian broadening of 0.2~eV. 

\section{\textit{Ab Initio} Dielectric Functions of GeSe and $\beta$-CuI}\label{sec:problem}
\begin{figure*}[h!]
    \centering
\includegraphics[width=\textwidth]{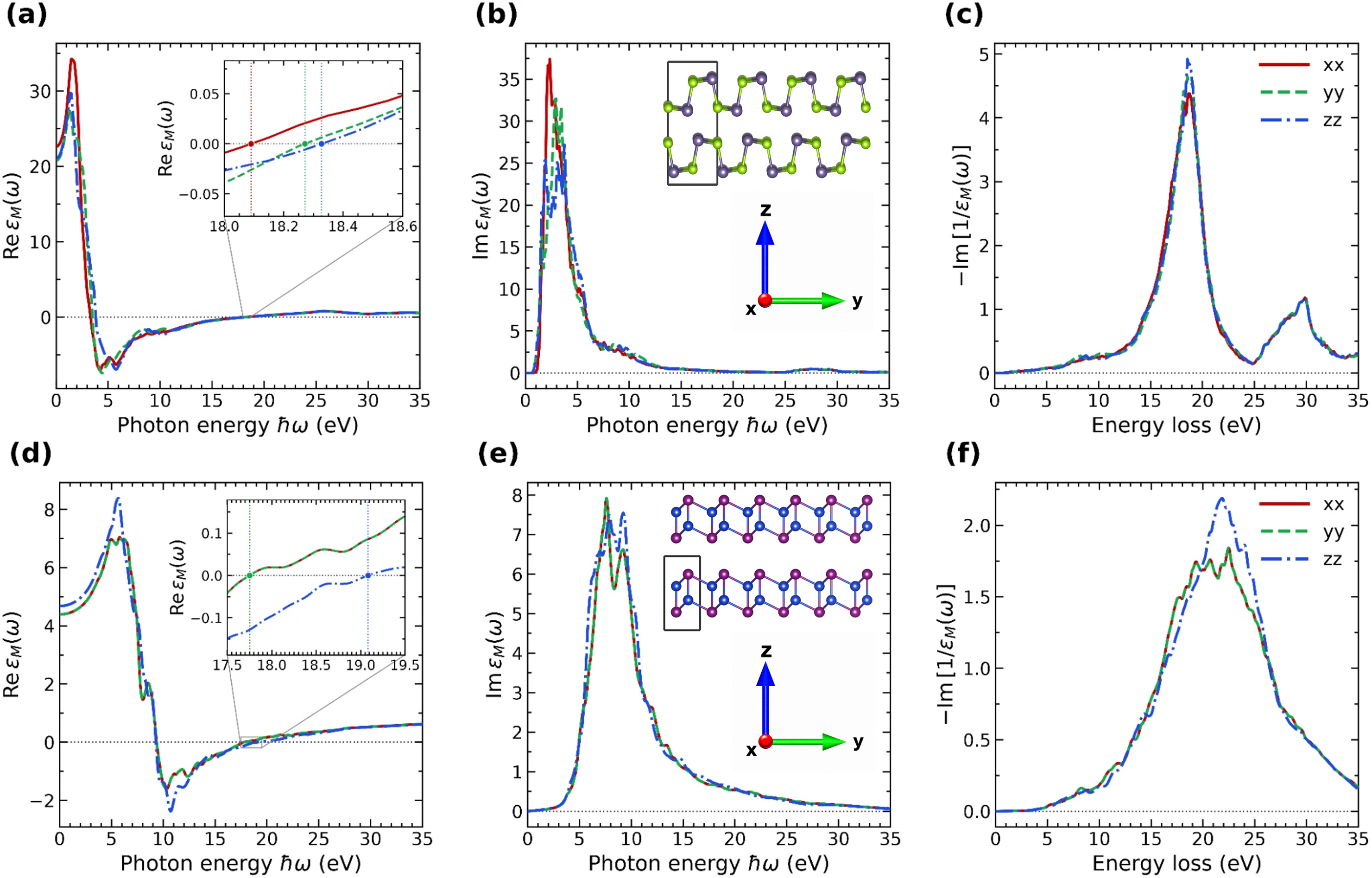}
    \caption{Dielectric properties of orthorhombic GeSe (top) and layered $\beta$-CuI (bottom): (a), (d) Real part of the dielectric tensor resolved along the three Cartesian coordinates. The hyperbolic ENZ window in the XUV is highlighted in the insets. (b), (e) Imaginary part of the dielectric function, and (c), (f) loss function. Insets: crystal structures of GeSe and $\beta$-CuI with the unit cell marked by the black box; Ge, Se, Cu, and I atoms are depicted as gray, green, blue, and purple spheres. }
    \label{fig:abinitio}
\end{figure*} 

\textit{Ab initio} calculations of the complex dielectric function of orthorhombic GeSe reveal three distinct regimes of anisotropic response (Figure~\ref{fig:abinitio}a,b). Across the visible and the near-ultraviolet region, interband transitions between the Se-$4p$/Ge-$4p$-dominated valence and conduction states induce strong orientational polarization up to about 5~eV~\cite{maki-alba07jpcm,gome-carv15prb,coro-cocc26arxiv}. After crossing zero near 4~eV, the real part remains negative in all directions up to $\sim$18~eV (Figure~\ref{fig:abinitio}a), reflecting a metallic-like collective valence-electron screening background, while the imaginary part descends monotonically (Figure~\ref{fig:abinitio}b). At higher energies, the dielectric tensor of GeSe enters the ENZ regime, with orthogonal zero-crossing roots (plasma frequencies) between 18.1 and 18.4~eV giving rise to pronounced peaks in the loss function (Figure~\ref{fig:abinitio}c) and a featureless profile in the imaginary part (Figure~\ref{fig:abinitio}b), in good agreement with historical measurements~\cite{eyma-otto77prb}. Deviations on the order of 0.5~eV compared to the experimental reference are attributed to the adopted IPA, as discussed  in previous work on the same level of theory~\cite{maki-alba07jpcm,gome-carv15prb,coro-cocc26arxiv}. Crystallographic anisotropy lifts the degeneracy among these directional roots~\cite{coro-cocc26arxiv}, yielding an ENZ splitting of 0.14~eV that opens narrow type-I and type-II hyperbolic bands along out-of-plane projections. Above 15~eV, both the real and imaginary parts remain extremely low in magnitude, marking the threshold to the XUV ``dielectric void'', where valence bands target distributed continuum states~\cite{coro-cocc26arxiv}. The secondary peak in the loss function around 30~eV (Figure~\ref{fig:abinitio}c) is due to interband excitations out of the $3d$-manifold localized near -25~eV below the Fermi energy~\cite{tani+90prb} targeting the conduction band~\cite{coro-cocc26arxiv}. 

The dielectric tensor of $\beta$-CuI exhibits a similar tripartite behavior across the 0--35~eV energy window. Due to its large band gap, the lowest-energy features in both the real and imaginary part of the dielectric function appear around 4~eV (Figure~\ref{fig:abinitio}d,e), driven by transitions from hybridized Cu-$3d$/I-$5p$ valence manifolds into Cu-$4s$ conduction states~\cite{Seifert_2021}. Absorption is dominated by two broad maxima covering the range 5-12~eV, while the real part exhibits a rather featureless profile with a slight change of slope around 8~eV, where the imaginary part displays a local minimum, and crossing zero near 10~eV. The dielectric permittivity remains negative up to about 22~eV, where the bulk plasmon resonance leads to a maximum in the loss function (Figure~\ref{fig:abinitio}f). Due to the larger electronic density compared to GeSe, losses in $\beta$-CuI form a broad maximum encompassing an energy range larger than 15~eV. Despite the qualitative similarities of the principal components of the dielectric function, anisotropy manifests itself via energetically well-separated roots in the real part, appearing at 17.75~eV and 19.08~eV in the in-plane and out-of-plane directions, respectively, leading to an ENZ directional splitting of 1.33~eV (Figure~\ref{fig:abinitio}d, inset).

This analysis demonstrates that the XUV hyperbolic windows of GeSe and $\beta$-CuI are hard to detect due to extreme ENZ compression, leading to deceptively flat, nearly featureless profiles competing against residual interband damping tails. Hence, manual assignment supported by visual inspection or standard numerical post-processing, which has been successfully adopted to identify natural hyperbolic windows in the infrared to visible region~\cite{essl+14acsph,gjer+17natcom,edal+20prm,pare+26small,pare+26nl}, is ineffective in the XUV. To reliably isolate plasmonic ENZ transitions from low-energy interband crossings and quantify how tensorial anisotropy trades off against dissipation to govern polariton propagation, we introduce a closed analytical framework capable of filtering and highlighting genuine collective resonances while distilling complex first-principles tensors into predictive material and electrodynamic descriptors (Table~\ref{tab:LST-parameters}).

\section{Generalized Lyddane-Sachs-Teller Model for XUV Hyperbolicity}\label{sec:model}
The starting point of the proposed model is the generalization of the LST formalism~\cite{lydd+41pr}, traditionally applied to polar optical phonons~\cite{fox10book}, to collective electronic excitations in the XUV regime. In this spectral range, the dielectric response is governed by plasma oscillations, driving both the real and imaginary parts of the permittivity toward zero. To isolate genuine bulk plasmon resonances, we initially impose a Drude-pass filter that restricts our analysis to ENZ transitions exhibiting a positive spectral slope:
\begin{equation}
\left. \dfrac{d\varepsilon_{1,ii}}{d\omega} \right|_{\omega_{\text{ENZ},i}} > 0,
\label{eq:filter}
\end{equation}
where $\varepsilon_{1,ii} \equiv \text{Re}[\varepsilon_{ii}]$ and $i \in \{x,y,z\}$. Next, we approximate the local real permittivity along each principal crystal axis by a Drude-like response,
\begin{equation}
\varepsilon_{1,ii}(\omega) \approx \varepsilon_{\infty,i} \left( 1 - \dfrac{\omega_{p,i}^2}{\omega^2} \right),
\label{eq:Drude}
\end{equation}
where $\omega_{p,i}$ denotes the effective directional plasma frequency and $\varepsilon_{\infty,i}$ is the asymptotic high-frequency background permittivity along axis $i$.
Near an ENZ transition frequency $\omega_{\text{ENZ},i}$, defined by $\varepsilon_{1,ii}(\omega_{\text{ENZ},i}) = 0$, the local optical dispersion is governed by the first-order term in the Taylor expansion:
\begin{equation}
\varepsilon_{1,ii}(\omega) \approx \left( \dfrac{d\varepsilon_{1,ii}}{d\omega} \right)_{\omega_{\text{ENZ},i}} (\omega - \omega_{\text{ENZ},i}).
\label{eq:epsilon_ENZ}
\end{equation}
Differentiating Eq.~\eqref{eq:Drude} with respect to frequency yields
\begin{equation}
\dfrac{d\varepsilon_{1,ii}}{d\omega} = \dfrac{2 \varepsilon_{\infty,i} \omega_{p,i}^2}{\omega^3}.
\label{eq:epsilon_derivative_ENZ}
\end{equation}
Substituting $\omega_{p,i}^2 = \omega_{\text{ENZ},i}^2$ into Eq.~\eqref{eq:epsilon_derivative_ENZ} at $\omega = \omega_{\text{ENZ},i}$ gives
\begin{equation}
\left( \dfrac{d\varepsilon_{1,ii}}{d\omega} \right)_{\omega_{\text{ENZ},i}} = \dfrac{2\varepsilon_{\infty,i}}{\omega_{\text{ENZ},i}},
\label{eq:slope_ENZ}
\end{equation}
which provides a closed analytical expression for the directional high-frequency background permittivity in terms of spectral quantities:
\begin{equation}
\varepsilon_{\infty,i} = \dfrac{\omega_{\text{ENZ},i}}{2} \left( \dfrac{d\varepsilon_{1,ii}}{d\omega} \right)_{\omega_{\text{ENZ},i}}.
\label{eq:epsilon_infty}
\end{equation}

To quantify tensorial anisotropy across any planar projection, we define the dynamic dielectric anisotropy index $\Lambda$ as the ratio of the evaluated ENZ spectral slopes along the in-plane ($\parallel$) and out-of-plane ($\perp$) axes:
\begin{equation}
\Lambda = \dfrac{(d\varepsilon_{1,\parallel} / d\omega)_{\omega_{\text{ENZ},\parallel}}}{(d\varepsilon_{1,\perp} / d\omega)_{\omega_{\text{ENZ},\perp}}}.
\label{eq:Lambda}
\end{equation}
The Drude-pass filter [Eq.~\eqref{eq:filter}] enforces $\Lambda > 0$. Physically, $\Lambda$ evaluates the competition in spectral stiffness (screening) between orthogonal crystal directions: $\Lambda > 1$ ($\Lambda < 1$) indicates steeper in-plane (out-of-plane) dispersion across the ENZ node, whereas $\Lambda \to 1$ signals dynamical isotropization. Inserting Eq.~\eqref{eq:epsilon_infty} for both principal projections into Eq.~\eqref{eq:Lambda} yields the generalized LST relation in the XUV:
\begin{equation}
\Lambda = \left( \dfrac{\varepsilon_{\infty,\parallel}}{\varepsilon_{\infty,\perp}} \right) \left( \dfrac{\omega_{\text{ENZ},\perp}}{\omega_{\text{ENZ},\parallel}} \right).
\label{eq:Lambda_model}
\end{equation}

To evaluate mode propagation quality across anisotropic bands, we generalize the standard figure of merit calculated along each principal axis $i$ ($\text{FOM}_i = |\varepsilon_{1,ii}| / \varepsilon_{2,ii}$) into an anisotropic figure of merit~\cite{coro-cocc26arxiv} $\mathcal{A}_{\text{FOM}}(\omega) = \left| \varepsilon_{1,\parallel}(\omega) - \varepsilon_{1,\perp}(\omega) \right|/[\varepsilon_{2,\parallel}(\omega) + \varepsilon_{2,\perp}(\omega)]$ which upon linearization and using $\Lambda$ becomes: 
\begin{equation}
    \mathcal{A}_{\text{FOM}}(\omega) = \Lambda \cdot \left( \dfrac{\varepsilon_{2,\perp}}{\varepsilon_{2,\parallel}} \right) \cdot \left| \dfrac{\omega - \omega_{\text{ENZ},\parallel}}{\omega - \omega_{\text{ENZ},\perp}} \right|.
\label{eq:AFOM}
\end{equation}
Denoting the directional ENZ spectral slopes as $s_i \equiv (d\varepsilon_{1,i}/d\omega)_{\omega_{\text{ENZ},i}}$, such that $\Lambda = s_\parallel / s_\perp$, we define the effective half-width plasmon damping rate along each principal axis by matching the linearized complex permittivity $\varepsilon_{ii}(\omega) \approx s_i [(\omega - \omega_{\text{ENZ},i}) + i\gamma_{\text{eff},i}]$ at the zero crossing (see Supporting Information for further details):
\begin{equation}
\gamma_{\text{eff},i} = \dfrac{\varepsilon_{2,ii}(\omega_{\text{ENZ},i})}{s_i}.
\label{eq:gamma_eff}
\end{equation}
To capture the total damping contribution across the anisotropic band, we introduce the average effective damping rate,
\begin{equation}
\Gamma_{\text{eff}}^{\text{weighted}} \equiv \dfrac{s_\parallel \gamma_{\text{eff},\parallel} + s_\perp \gamma_{\text{eff},\perp}}{s_\parallel + s_\perp},
\label{eq:Gamma_weighted}
\end{equation}
which weights directional losses by their respective ENZ spectral rigidities ($s_\parallel, s_\perp$).
Across the hyperbolic band $\Omega_{\text{hyper}} = [\omega_{\text{ENZ},\parallel}, \omega_{\text{ENZ},\perp}]$ of spectral width $\Delta\omega_{\text{ENZ}} = |\omega_{\text{ENZ},\perp} - \omega_{\text{ENZ},\parallel}|$, assuming a near-isotropic loss background ($\Lambda \approx 1$), the peak value $\mathcal{A}_{\text{FOM}}^{\text{max}}$ occurs at the resonant band edge, where one permittivity component vanishes while the orthogonal one reaches $|\varepsilon_1| \approx s \Delta\omega_{\text{ENZ}}$:
\begin{equation}
\mathcal{A}_{\text{FOM}}^{\text{max}} \approx \dfrac{\Delta\omega_{\text{ENZ}}}{\gamma_{\text{eff}}} = \dfrac{2  \Delta\omega_{\text{ENZ}}}{\gamma_\perp},
\label{eq:afom_max}
\end{equation}
where $\gamma_{\text{eff}} = \gamma_\perp / 2$ is the effective half-width at half-maximum valence-plasmon damping rate.

To quantify the total available hyperbolic spectral weight for a given crystal across the entire hyperbolic window, we introduce the integrated hyperbolic capacity, 
\begin{equation}
    \mathcal{I}_{\text{hyper}}\equiv \int_{\Omega_{\text{hyper}}} \mathcal{A}_{\text{FOM}}(\omega)\,d\omega.
\end{equation}
leading to the compact scaling law:
\begin{equation}
\mathcal{I}_{\text{hyper}}= \dfrac{1}{2} \dfrac{(\Delta\omega_{\text{ENZ}})^2}{\Gamma_{\text{eff}}^{\text{weighted}}}.
\label{eq:I_hyper}
\end{equation}
Expressing the ENZ splitting as $\Delta\omega_{\text{ENZ}} = \omega_{\text{ENZ},\parallel} \left| 1 - \Lambda (\varepsilon_{\infty,\perp} / \varepsilon_{\infty,\parallel}) \right|$ links the hyperbolic capacity to the crystal anisotropy via $\Lambda$ and the directional high-frequency background permittivity $\varepsilon_{\infty, \{\parallel, \perp\}}$:
\begin{equation}
\mathcal{I}_{\text{hyper}}= \dfrac{\omega_{\text{ENZ},\parallel}^2}{2 \, \Gamma_{\text{eff}}^{\text{weighted}}} \left| 1 - \Lambda \dfrac{\varepsilon_{\infty,\perp}}{\varepsilon_{\infty,\parallel}} \right|^2.
\label{eq:I_hyper_LST}
\end{equation}
Taken together, Eq.~\eqref{eq:I_hyper} and Eq.~\eqref{eq:I_hyper_LST} reveal a powerful design rule: since $\mathcal{I}_{\text{hyper}}$ scales with the square of the directional ENZ splitting ($\Delta\omega_{\text{ENZ}}^2$) and inversely with $\Gamma_{\text{eff}}^{\text{weighted}}$, maximizing structural anisotropy while suppressing interband damping provides a direct lever to engineer broadband XUV hyperbolic performance.

These microscopic descriptors are directly connected to macroscopic interface electrodynamics. The $p$-polarized Fresnel reflection coefficient $r_p(\omega)$, which dictates the near-field local density of optical states and Purcell enhancement factor~\cite{novo-hech12book}, is governed by the effective permittivity $\varepsilon_{\text{eff}}(\omega) = \sqrt{\varepsilon_{\parallel}(\omega)\varepsilon_{\perp}(\omega)}$~\cite{land-lifs84book}:
\begin{equation}
r_p(\omega) = \dfrac{\varepsilon_{\text{eff}}(\omega) - 1}{\varepsilon_{\text{eff}}(\omega) + 1}.
\label{eq:rp}
\end{equation}
In the immediate vicinity of an in-plane ENZ crossing ($\omega \approx \omega_{\text{ENZ},\parallel}$), expanding $\varepsilon_{\parallel}(\omega)$ to the first order using Eq.~\eqref{eq:epsilon_ENZ} while retaining the slowly varying complex out-of-plane permittivity $\varepsilon_{\perp}(\omega) \approx \varepsilon_{\perp}(\omega_{\text{ENZ},\parallel})$ yields:
\begin{equation}
\varepsilon_{\text{eff}}(\omega) \approx \sqrt{ \left( \dfrac{d\varepsilon_{1,\parallel}}{d\omega} \right)_{\omega_{\text{ENZ},\parallel}} \varepsilon_{\perp}(\omega_{\text{ENZ},\parallel}) \, (\omega - \omega_{\text{ENZ},\parallel}) }.
\label{eq:eps_eff_expanded}
\end{equation}
By introducing the complex collective control parameter $\beta = \beta_1 + i\beta_2$, defined as the product of the in-plane ENZ spectral stiffness and the complex orthogonal dielectric screening,
\begin{equation}
\beta \equiv \left( \dfrac{d\varepsilon_{1,\parallel}}{d\omega} \right)_{\omega_{\text{ENZ},\parallel}} \cdot \varepsilon_{\perp}(\omega_{\text{ENZ},\parallel}) = \Lambda \left( \dfrac{d\varepsilon_{1,\perp}}{d\omega} \right)_{\omega_{\text{ENZ},\perp}} \cdot \varepsilon_{\perp}(\omega_{\text{ENZ},\parallel}),
\label{eq:beta}
\end{equation}
the effective permittivity takes the compact form:
\begin{equation}
\varepsilon_{\text{eff}}(\omega) \approx \sqrt{\beta (\omega - \omega_{\text{ENZ},\parallel})}.
\label{eq:simplified-epsilon}
\end{equation}
Inserting Eq.~\eqref{eq:simplified-epsilon} into Eq.~\eqref{eq:rp} delivers an analytical form of the near-field reflection coefficient in the ENZ limit:
\begin{equation}
r_p(\omega) \approx \dfrac{\sqrt{\beta(\omega - \omega_{\text{ENZ},\parallel})} - 1}{\sqrt{\beta(\omega - \omega_{\text{ENZ},\parallel})} + 1}.
\label{eq:r_p-model}
\end{equation}
The topological transition into the hyperbolic regime appears as a square-root branch-point singularity regulated entirely by the parameter $\beta$: its real component $\beta_1$ controls the hyperbolic confinement strength, whereas the imaginary part $\beta_2$ introduces phase contamination that degrades polaritonic coherence. 

This connection is evident by examining the spectral dispersion of anisotropic plasmon polaritons at the crystal interface. The complex in-plane wavevector of the hyperbolic mode connects directly to the effective in-plane permittivity:
\begin{equation}
q_\parallel(\omega) = q_1(\omega) + i q_2(\omega) \propto \dfrac{1}{\sqrt{\varepsilon_{\parallel}(\omega)}}.
\label{eq:q-epsilon}
\end{equation}
Here, the real part $q_1(\omega) = 2\pi/\lambda_p(\omega)$ governs spatial confinement via the polariton wavelength $\lambda_p(\omega)$, while the imaginary part $q_2(\omega) = 1/[2 L_p(\omega)]$ dictates damping over the intensity decay length $L_p(\omega)$. Their ratio
\begin{equation}
\dfrac{q_1(\omega)}{q_2(\omega)} = \dfrac{4\pi L_p(\omega)}{\lambda_p(\omega)}
\label{eq:ratio_qlambda}
\end{equation}
quantifies the trade-off between attenuation and propagation. Substituting $\beta = \beta_1 + i \beta_2$ into Eq.~\eqref{eq:simplified-epsilon}, the complex wavevector [Eq.~\eqref{eq:q-epsilon}] scales as:
\begin{equation}
q_\parallel(\omega) \propto \dfrac{1}{\sqrt{(\beta_1 + i \beta_2)(\omega - \omega_{\text{ENZ},\parallel})}}.
\end{equation}
In polar representation, $\beta = |\beta| e^{i\theta}$ with $|\beta| = \sqrt{\beta_1^2 + \beta_2^2}$ and $\theta = \arctan(\beta_2 / \beta_1)$, the real and imaginary parts of $q_{\parallel}$ separate into:
\begin{align}
q_1(\omega) &\propto \dfrac{1}{(\beta_1^2 + \beta_2^2)^{1/4}} \cos\left(\dfrac{\theta}{2}\right) \dfrac{1}{\sqrt{\omega - \omega_{\text{ENZ},\parallel}}},
\label{eq:q1_scaling} \\
q_2(\omega) &\propto \dfrac{1}{(\beta_1^2 + \beta_2^2)^{1/4}} \sin\left(\dfrac{\theta}{2}\right) \dfrac{1}{\sqrt{\omega - \omega_{\text{ENZ},\parallel}}},
\label{eq:q2_scaling}
\end{align}
yielding an analytical expression for the confinement ratio [Eq.~\eqref{eq:ratio_qlambda}]:
\begin{equation}
\dfrac{q_1(\omega)}{q_2(\omega)} = \dfrac{4\pi L_p(\omega)}{\lambda_p(\omega)} = \cot\left(\dfrac{\theta}{2}\right) = \dfrac{\sqrt{\beta_1^2 + \beta_2^2} + \beta_1}{\beta_2}.
\label{eq:ratio}
\end{equation}
In the loss-dominated limit ($\beta_2 \gg \beta_1$), $\theta \to \pi/2$ and $q_1/q_2 \to 1$ establish the damped baseline. Conversely, when the rigidity-to-loss balance equilibrates ($\beta_1 \approx \beta_2$), as frequently occurring in the XUV ENZ window, the phase locks to $\theta = \pi/4$, setting a universal topological threshold:
\begin{align}
    & \dfrac{q_1(\omega)}{q_2(\omega)} = \cot\left(\dfrac{\pi}{8}\right) = \sqrt{2} + 1 \approx 2.414, \\
    & L_p = \dfrac{\sqrt{2}+1}{4\pi} \lambda_p \approx 0.192 \, \lambda_p.
    \label{eq:ratio-exact}
\end{align}
Equation~\eqref{eq:ratio-exact} marks the boundary between dissipation-choked modes and momentum-confined polaritons capable of sustaining sub-diffractive field enhancement and XUV radiation concentration, even as intensity attenuates within less than 20\% of the compressed polariton wavelength. 

\begin{table}[hptb]
\centering
\caption{Summary of relevant descriptors in the generalized LST framework.}
\label{tab:LST-parameters}
\small
\begin{tabularx}{\textwidth}{>{}l >{\raggedright\arraybackslash}p{4.2cm} >{\raggedright\arraybackslash}p{4.8cm} >{\raggedright\arraybackslash}X}
\toprule
\textbf{Symbol} & \textbf{Name} & \textbf{Definition} & \textbf{Physical Connection} \\
\midrule

\multicolumn{4}{l}{\textbf{Spectral Window and Boundaries}} \\
\midrule
$\omega_{\text{ENZ},i}$ & ENZ frequency & $\varepsilon_{1}(\omega_{\text{ENZ},i}) = 0, \; i \in \{\parallel, \perp\}$ & Zero-crossings of $\varepsilon_{1,ii}(\omega)$ in the XUV region. \\
$\Delta\omega_{\text{ENZ}}$ & ENZ directional splitting & $|\omega_{\text{ENZ},\perp} - \omega_{\text{ENZ},\parallel}|$ & Separation between directional ENZ roots. \\

\midrule
\multicolumn{4}{l}{\textbf{Dielectric \& Structural Anisotropy}} \\
\midrule
$\beta$ & Collective Control Parameter & $\Lambda \left. \dfrac{d\varepsilon_\parallel}{d\omega} \right|_{\omega_{\text{ENZ},\parallel}} \varepsilon_\perp(\omega_{\text{ENZ},\parallel})$ & Weights effective permittivity scaling $\varepsilon_{\text{eff}} \approx \sqrt{\beta(\omega - \omega_{\text{ENZ},\parallel})}$. \\
$\varepsilon_{\infty,i}$ & Background permittivity & $\dfrac{\omega_{\text{ENZ},i} \cdot \beta_i}{2}$ & High-frequency residual screening \\
$\Lambda$ & Dynamic Dielectric Anisotropy Index & $\dfrac{\beta_\parallel}{\beta_\perp} = \left(\dfrac{\varepsilon_{\infty,\parallel}}{\varepsilon_{\infty,\perp}}\right) \left(\dfrac{\omega_{\text{ENZ},\perp}}{\omega_{\text{ENZ},\parallel}}\right)$ & $\Lambda > 1 \to$ Type-II hyp.; $\Lambda < 1 \to$ Type-I hyp.; $\Lambda \approx 1 \to$ isotropy \\

\midrule
\multicolumn{4}{l}{\textbf{Dissipation \& Losses}} \\
\midrule
$\gamma_{\mathrm{eff},i}$ & Directional damping rate & $\dfrac{\text{Im}[\varepsilon_i(\omega_{\mathrm{ENZ},i})]}{s_i}$ & Half-width at half-maximum (HWHM) near ENZ node. \\
$\Gamma_{\mathrm{eff}}^{\mathrm{weighted}}$ & Dispersion-weighted damping & $\dfrac{s_\parallel \gamma_{\mathrm{eff},\parallel} + s_\perp \gamma_{\mathrm{eff},\perp}}{s_\parallel + s_\perp}$ & Average loss rate weighted by directional spectral rigidities ($s_i$). \\

\midrule
\multicolumn{4}{l}{\textbf{Anisotropic \& Hyperbolic Performance}} \\
\midrule
$\mathcal{A}_{\text{FOM}}(\omega)$ & Anisotropic figure of merit & $\dfrac{\left| \varepsilon_{1,\parallel}(\omega) - \varepsilon_{1,\perp}(\omega) \right|}{\varepsilon_{2,\parallel}(\omega) + \varepsilon_{2,\perp}(\omega)}$ & Anisotropy-to-loss ratio. \\
$\mathcal{A}_{\text{FOM}}^{\mathrm{max}}$ & Peak Figure of Merit & $\dfrac{\Delta\omega_{\mathrm{ENZ}}}{\gamma_{\mathrm{eff}}}$ & Theoretical threshold at resonance assuming isotropic loss background. \\
$\mathcal{I}_{\text{hyper}}$ & Integrated Hyperbolic Capacity & $\dfrac{\omega_{\text{ENZ},\parallel}^2}{2 \Gamma_{\text{eff}}^{\text{weighted}}} \left| 1 - \Lambda \dfrac{\varepsilon_{\infty,\perp}}{\varepsilon_{\infty,\parallel}} \right|^2$ & Integrated $\mathcal{A}_{\text{FOM}}$ over the entire hyperbolic window. \\

\midrule
\multicolumn{4}{l}{\textbf{Near-Field Coupling }} \\
\midrule
$r_p(\omega)$ & $p$-Polarized Reflection Coefficient & $\dfrac{\sqrt{\beta(\omega - \omega_{\text{ENZ},\parallel})} - 1}{\sqrt{\beta(\omega - \omega_{\text{ENZ},\parallel})} + 1}$ & Interface coupling. \\
$q_1 / q_2$ & Polar Transport Ratio & $\cot\left(\dfrac{\theta}{2}\right) = \dfrac{\sqrt{\beta_1^2 + \beta_2^2} + \beta_1}{\beta_2}$ & $(4\pi L_p)/\lambda_p(\omega)$. \\

\bottomrule
\end{tabularx}
\end{table}

\section{Harvesting XUV Plasmon Polaritons in GeSe and CuI}\label{sec:performance}

To isolate ENZ hyperbolic windows and extract the microscopic parameters delivered by our generalized LST framework (Section~\ref{sec:model}), we apply a two-step numerical workflow. First, the Drude-pass filter [Eq.~\eqref{eq:filter}] evaluates the numerical derivative $d\varepsilon_{1,ii}/d\omega$ across all zero-crossing roots ($\varepsilon_{1,ii} = 0$), rejecting anomalous dispersion crossings associated with low-energy interband absorption. Second, for valid positive-slope roots, we perform a localized linear regression of $\varepsilon_{1,ii}(\omega)$ within a $\pm 0.5\text{ eV}$ window centered at $\omega_{\text{ENZ},i}$ to extract the directional slopes $s_i = (d\varepsilon_{1,ii}/d\omega)_{\omega_{\text{ENZ},i}}$ and effective damping rates $\gamma_{\text{eff},i} = \varepsilon_{2,ii}(\omega_{\text{ENZ},i})/s_i$.

\subsection{Anisotropic Figure of Merit and Hyperbolic Performance}

\begin{figure*}[h!]
    \centering
    \includegraphics[width=\textwidth]{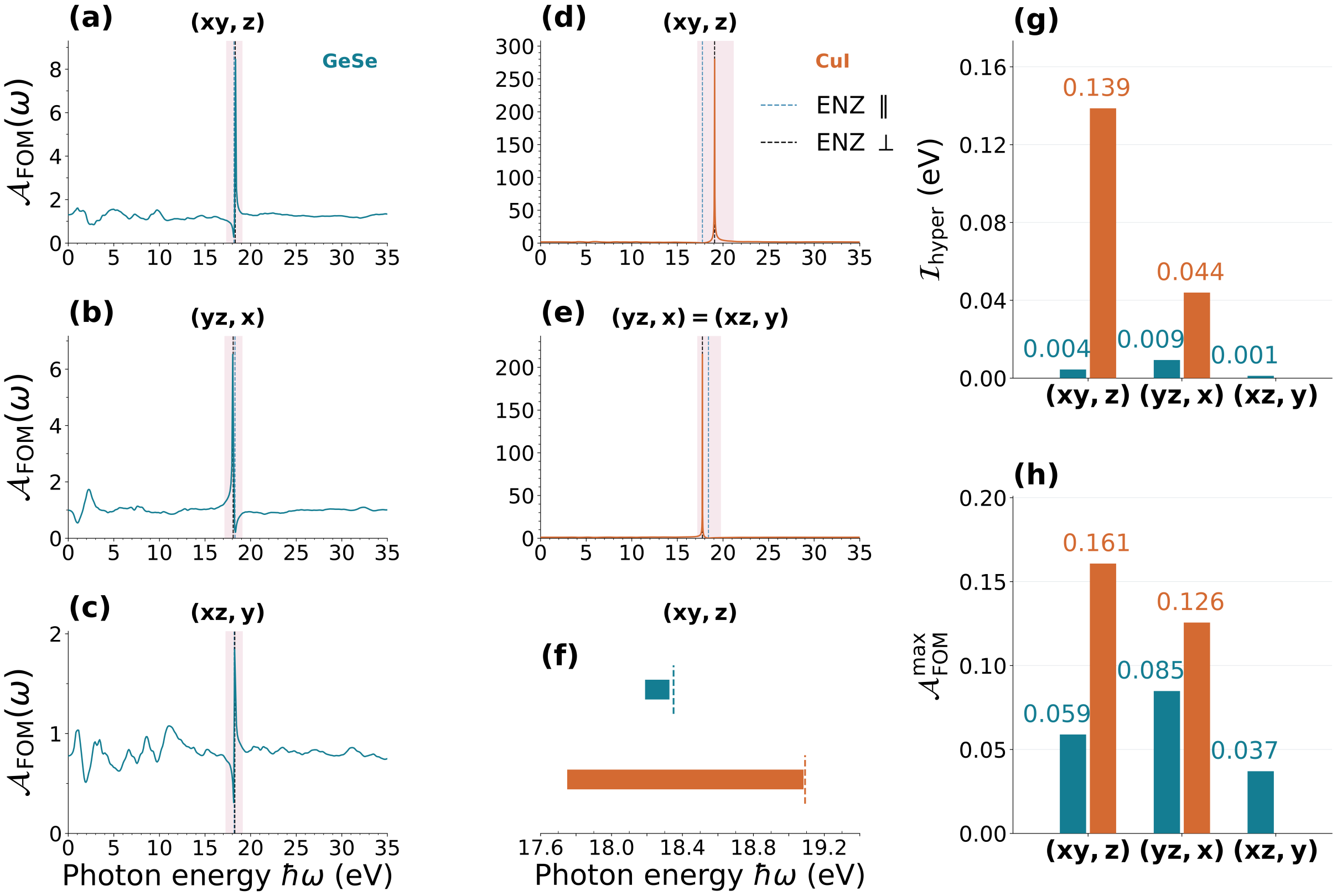}
    \caption{Anisotropic figure of merit of orthorhombic GeSe evaluated along the three principal crystal orientations: (a) $\parallel \equiv (xy), \perp \equiv z$, (b) $\parallel \equiv (yz), \perp \equiv x$, and (c) $\parallel \equiv (xz), \perp \equiv y$; and for layered $\beta$-CuI along (d) the natural out-of-plane stacking direction [$\parallel \equiv (xy), \perp \equiv z$] and (e) the anomalous in-plane orientation. Shaded regions highlight the ENZ hyperbolic windows. (f) Magnified ENZ directional splitting for GeSe (teal) and $\beta$-CuI (orange), corresponding to the dotted boundary markers in (a)–(e). The dashed segments mark the frequency of the maximum value of $\mathcal{A}_{\text{FOM}}(\omega)$. (g) Integrated hyperbolic capacity $\mathcal{I}_{\text{hyper}}$ evaluated across the entire ENZ window and (h) analytical peak figure of merit $\mathcal{A}_{\text{FOM}}^{\text{max}}$ computed for both crystals across their respective directional channels.}
    \label{fig:AFOM}
\end{figure*}

Applying Eq.~\eqref{eq:AFOM}, we calculate the frequency-resolved anisotropic figure of merit for GeSe and $\beta$-CuI across the 0--35~eV energy range explored. By filtering out non-plasmonic zero-crossings, $\mathcal{A}_{\text{FOM}}(\omega)$ serves as a sensitive visual indicator contrasting high-energy plasmonic anisotropy against low-energy transition background. For orthorhombic GeSe (Figure~\ref{fig:AFOM}a-c), the response in the 0--15~eV range exhibits prominent spectral oscillations, reflecting strong low-energy structural anisotropy and interband absorption~\cite{maki-alba07jpcm,gome-carv15prb,shi+15nl}. In the XUV ENZ region ($\sim$18~eV), $\mathcal{A}_{\text{FOM}}(\omega)$ displays a resonance peak with amplitude depending on crystallographic orientation. When the out-of-plane channel is aligned with the layer-stacking axis ($\perp \equiv z$, Figure~\ref{fig:AFOM}a), the strong structural decoupling yields the maximum amplitude enhancement. Conversely, along the $\perp \equiv y$ channel (Figure~\ref{fig:AFOM}c), the peak magnitude at the plasma frequency is less than twice that of the low-energy interband oscillations. This behavior demonstrates that in the $(xz, y)$ crystallographic cut, GeSe acts as an optically quasi-isotropic medium.

Layered $\beta$-CuI exhibits a fundamentally different profile (Figure~\ref{fig:AFOM}d,e). Across the 0--15~eV region, $\mathcal{A}_{\text{FOM}}(\omega)$ remains uniformly suppressed due to the highly isotropic background of the dielectric tensor. Near the plasma frequency ($\sim$18--19~eV), however, $\mathcal{A}_{\text{FOM}}(\omega)$ displays a sharp, resonance peak along both normal (Figure~\ref{fig:AFOM}d) and anomalous (Figure~\ref{fig:AFOM}e) orientations. The comparable peak heights across both configurations confirm that high-energy plasmonic anisotropy operates mostly independently of illumination geometry, with maximum field decoupling occurring along the natural out-of-plane exfoliation axis.

Evaluating the ability of a material to sustain hyperbolic polaritons requires accounting for both operational bandwidth and effective dissipation. This metric, provided by the hyperbolic capacity, $\mathcal{I}_{\text{hyper}}$ [Eq.~\eqref{eq:I_hyper}] captures the interplay between the directional ENZ splitting (Figure~\ref{fig:AFOM}f) and the dispersion-weighted damping rate $\Gamma_{\text{eff}}^{\text{weighted}}$. Since $\beta$-CuI features a broad ENZ window ($\Delta E_{\text{ENZ}} \approx 1.33\text{ eV}$) compared to the narrower splitting in GeSe ($\Delta E_{\text{ENZ}} \approx 0.14\text{ eV}$), its integrated capacity is substantially higher (Figure~\ref{fig:AFOM}g). Specifically, $\beta$-CuI achieves its maximum hyperbolic performance along the natural stacking direction, $\parallel \equiv (xy), \perp \equiv z$, whereas its anomalous channel is reduced by one-third. For GeSe, the maximum capacity occurs for $(yz, x)$ followed by the exfoliation axis $(xy,z)$, whereas for $\perp \equiv y$ the performance drops to $\mathcal{I}_{\text{hyper}} \approx 10^{-3}\text{ eV}$. These integrated trends align qualitatively with the peak figure of merit $\mathcal{A}_{\text{FOM}}^{\text{max}}$ [Eq.~\eqref{eq:afom_max}] shown in Figure~\ref{fig:AFOM}h. However, since $\mathcal{A}_{\text{FOM}}^{\text{max}}$ evaluates only local resonant limits, it compresses directional differences that are otherwise highlighted by the quadratic bandwidth dependence $(\Delta E_{\text{ENZ}})^2$ in $\mathcal{I}_{\text{hyper}}$ [Eq.~\eqref{eq:I_hyper}]. 

\subsection{$p$-Polarized Fresnel Reflection}

To bridge microscopic anisotropic descriptors discussed above, $\mathcal{A}_{\text{FOM}}$ and $\mathcal{I}_{\text{hyper}}$, with near-field polaritonic observables, we analyze the $p$-polarized Fresnel reflection coefficient [Eq.~\eqref{eq:rp}]. In the quasistatic near-field regime, $r_p(\omega)$ governs the local density of optical states and dictates the Purcell enhancement experienced by a nano-emitter placed near the crystal surface~\cite{novo-hech12book}. Within a hyperbolic window ($\varepsilon_{1,\parallel} \varepsilon_{1,\perp} < 0$), $r_p(\omega)$ becomes a complex quantity, with the magnitude $|r_p| \to 1$ signaling the excitation of bound hyperbolic surface polaritons. In the following, we compare $|r_p(\omega)|$ evaluated from first-principles data via Eq.~\eqref{eq:rp} against the analytical line shapes derived within our generalized LST framework [Eq.~\eqref{eq:r_p-model}].

\begin{figure*}[h!]
    \centering
    \includegraphics[width=\textwidth]{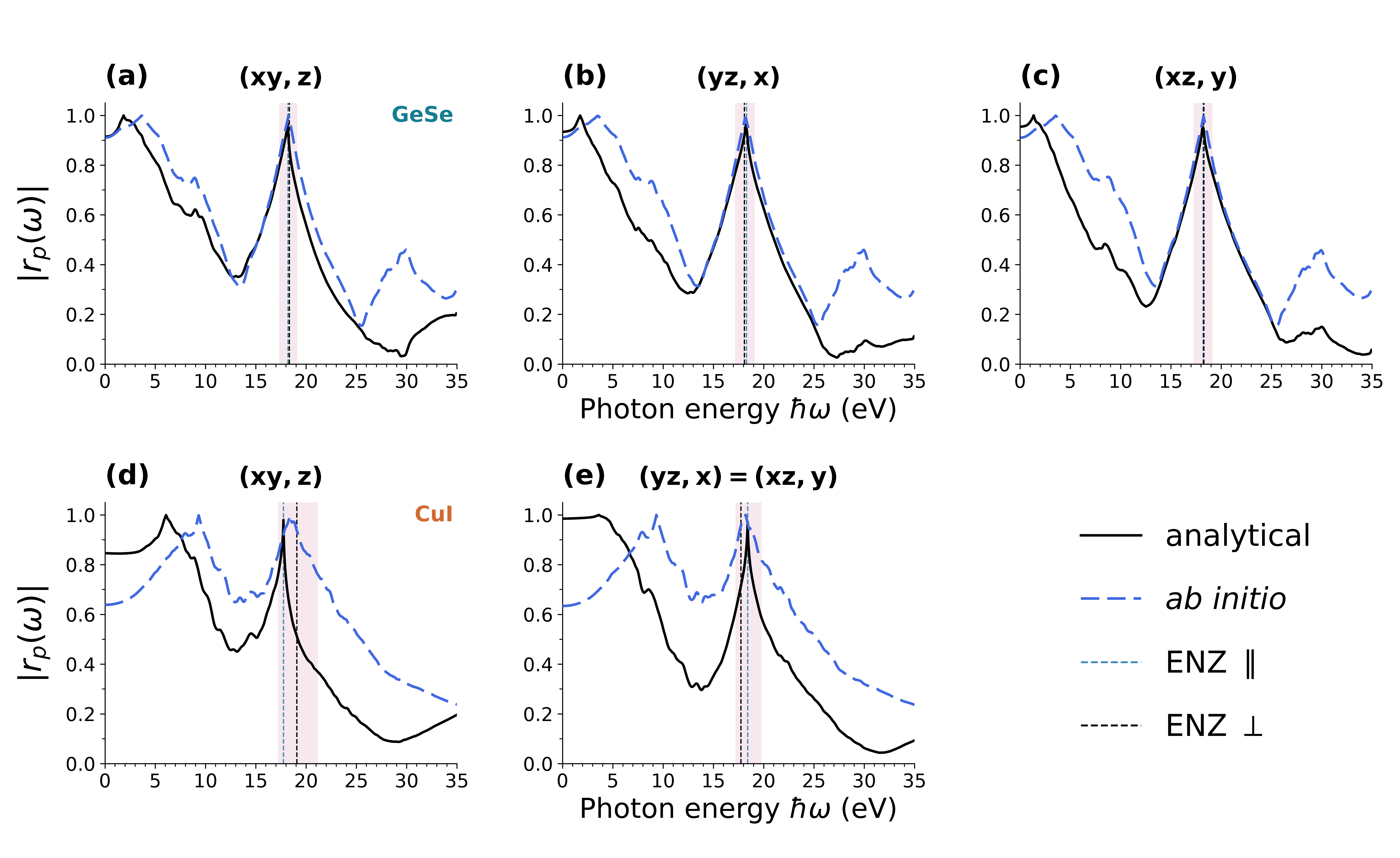}
    \caption{a) Near-field $p$-polarized reflection coefficient $r_p(\omega)$ computed analytically from Eq.~\eqref{eq:r_p-model} (black solid line) and from the first-principles data using Eq.~\eqref{eq:rp} (blue dashed line) for GeSe along the three inequivalent cuts: (a) $\parallel \equiv (xy)$, $\perp \equiv z$, (b) $\parallel \equiv (yz)$, $\perp \equiv x$, and (c) $\parallel \equiv (xz)$, $\perp \equiv y$; and $\beta$-CuI (d) along the natural stacking [$\parallel \equiv (xy)$, $\perp \equiv z$] and (e) the anomalous in-plane orientation. Colored areas mark the ENZ window, with roots indicated by dashed blue and black bars along the in-plane and out-of-plane directions, respectively.}
    \label{fig:purcell}
\end{figure*}

For orthorhombic GeSe, the two approaches demonstrate remarkable agreement across the 0--25~eV window. The sharp resonances $|r_p| \to 1$ appearing around 18~eV along all three crystallographic cuts (Figure~\ref{fig:purcell}a-c) confirm the plasmon-polaritonic character of the corresponding ENZ zero-crossings in the permittivity (Figure~\ref{fig:abinitio}a). Remarkably, the LST model mirrors the first-principles line shapes almost identically along both ascending and descending profiles. This agreement extends into lower energies: except for a rigid energy shift increasing from the $(xy,z)$ orientation to the $(yz,x)$ cut and maximized in the $(xz,y)$ direction, the model accurately reproduces the spectral slope between 4 and 14~eV, including local non-monotonic deviations near 10~eV. The analytical expression [Eq.~\eqref{eq:r_p-model}] also captures the near-unity interband reflection maximum around 4~eV, where the real permittivity transitions from positive to negative (Figure~\ref{fig:abinitio}a). However, as expected from the construction of the model, it slightly underestimate the resonance energy along all three directions (Figure~\ref{fig:purcell}a-c). The only spectral feature not reproduced by the model is the maximum at $\sim$30~eV, corresponding to the secondary peak in the loss function (Figure~\ref{fig:abinitio}c) stemming from semicore Ge-$3d$ transitions to the conduction region~\cite{tani+90prb,coro-cocc26arxiv}. 

In the case of $\beta$-CuI, the model performs less accurately at lower energies (Figure~\ref{fig:purcell}d,e), featuring an unphysical $|r_p| \to 1$ plateau in the 0--5~eV region along the anomalous orientation and overestimating the static baseline in the normal direction by $\sim$30\%. This discrepancy arises from the adopted ENZ Drude ansatz neglecting low-energy interband screening, which is significantly stronger in $\beta$-CuI compared to GeSe. Additionally, the localized interband maximum appearing near 10~eV in the \textit{ab initio} description is significantly underestimated by the LST model along the natural stacking direction (Figure~\ref{fig:purcell}d) and even absent in the anomalous orientation (Figure~\ref{fig:purcell}d). This causes the model to predict a monotonic decrease down to a deep minimum at $\sim$13~eV that is over 50\% lower in magnitude than the \textit{ab initio} reference. In the target high-energy ENZ region (15--18~eV), however, $|r_p(\omega)|$ undergoes a steep increase that culminates in a $|r_p| \to 1$ resonance at the plasma frequencies (Figure~\ref{fig:purcell}d,e). The overall plasmon-polaritonic behavior in the XUV operational window is therefore successfully captured, despite ascending and descending slopes derived from the model being steeper than the first-principles reference. 

\subsection{Microscopic Dissipation and Polar Phase Evolution}

\begin{figure*}[h!]
    \centering
    \includegraphics[width=\textwidth]{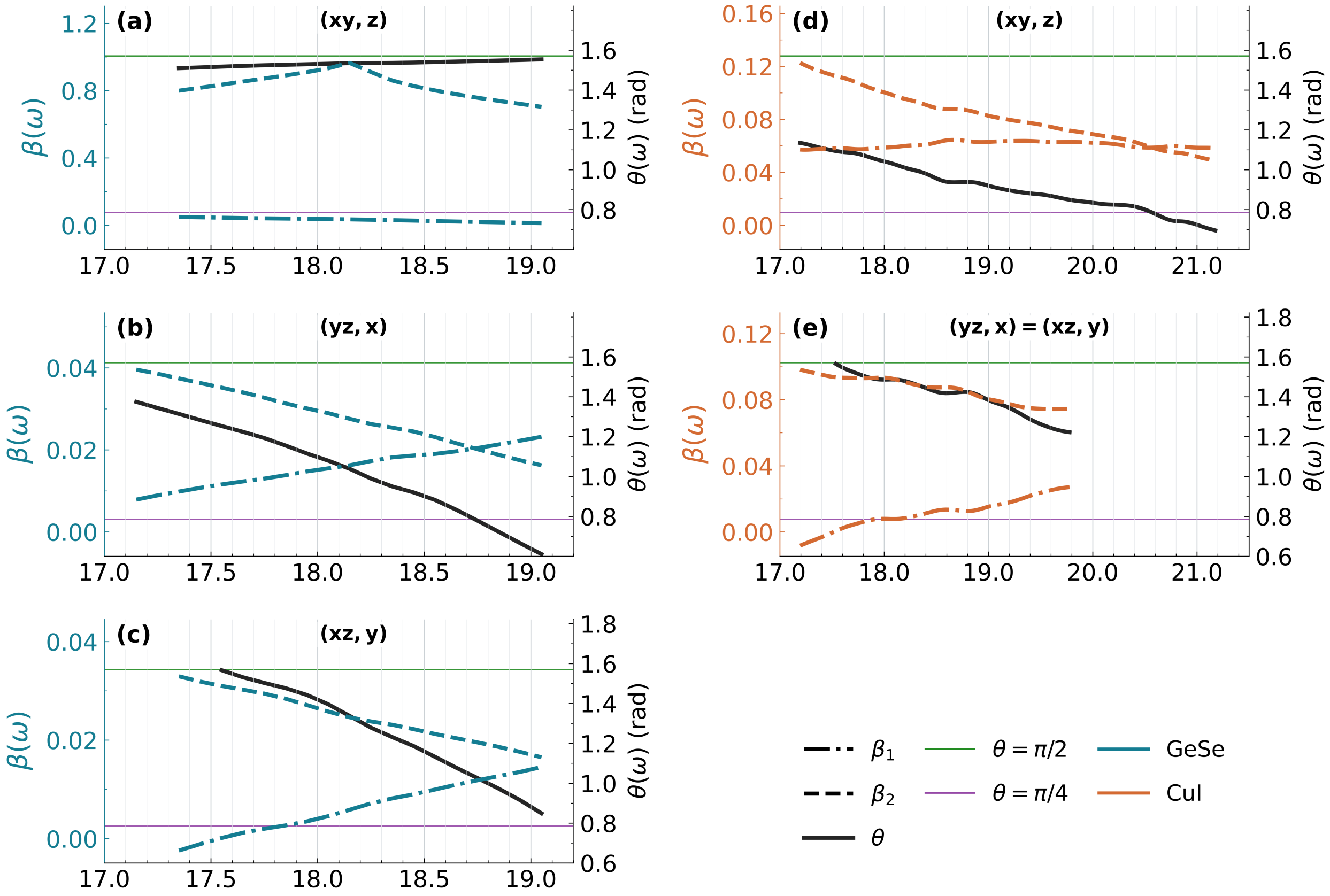}
    \caption{Real and imaginary parts of the control parameter $\beta(\omega) = \beta_1(\omega) + i\beta_2(\omega)$ in the ENZ XUV regime alongside the phase $\theta(\omega) = \arctan(\beta_1(\omega)/\beta_2(\omega))$, evaluated in the ENZ windows of orthorhombic GeSe along (a) $(xy, z)$, (b) $(yz, x)$, and (c) $(xz, y)$; and $\beta$-CuI along (d) the natural stacking $(xy, z)$ and (e) the in-plane anomalous orientation $(yz, x) = (xz, y)$. Horizontal green and violet lines mark the loss-dominated limit ($\theta = \pi/2 \approx 1.57$~rad) and the topological propagation threshold ($\theta = \pi/4 \approx 0.785$~rad), respectively.}
    \label{fig:beta-theta}
\end{figure*}

To unravel the role of microscopic dissipation channels, which remain hidden in the anisotropic material descriptors $\mathcal{A}_{\text{FOM}}$, $\mathcal{A}_{\text{FOM}}^{\text{max}}$, and $\mathcal{I}_{\text{hyper}}$, we inspect the spectral evolution of the control parameter $\beta(\omega) = \beta_1(\omega) + i\beta_2(\omega)$ and its polar phase $\theta(\omega) = \arctan(\beta_2 / \beta_1)$ (Figure~\ref{fig:beta-theta}). In orthorhombic GeSe, striking differences emerge between the natural layer-stacking direction (Figure~\ref{fig:beta-theta}a) and the two in-plane anisotropic cuts (Figure~\ref{fig:beta-theta}b,c). Along the exfoliation axis, the imaginary component $\beta_2$ dominates over the real part $\beta_1$ by more than an order of magnitude, peaking near $\beta_2 \approx 0.98$ at the predicted plasma frequency ($\sim$18.2~eV). Consequently, the polar phase $\theta(\omega)$ remains locked to the loss-dominated limit $\theta \approx \pi/2$. Conversely, along the $(yz, x)$ and $(xz, y)$ channels, $\beta_1$ and $\beta_2$ are of comparable magnitude and cross each other in the upper part of the ENZ window, at 18.3~eV and 18.7~eV, respectively. This causes the polar phase to descend steeply across the ENZ window, crossing below the topological threshold $\theta = \pi/4$ near 19.0~eV and signaling a transition into a momentum-confined polaritonic regime.

The electrodynamic balance in $\beta$-CuI exhibits a distinct behavior across its two inequivalent cuts (Figure~\ref{fig:beta-theta}d,e). Along the natural stacking direction $(xy, z)$, where the ENZ window is widest (17.2--21.2~eV), the real part remains nearly constant ($\beta_1 \approx 0.06$), while the imaginary part $\beta_2$ decreases monotonically from 0.12 down to 0.05, crossing $\beta_1$ at $\sim$20.6~eV. As a result, the polar phase starts at an intermediate value ($\theta \approx 1.15$~rad) and decreases steadily, crossing the threshold $\theta = \pi/4$ at 20.6~eV when $\beta_2 < \beta_1$. Along the in-plane anomalous orientation [$(yz, x) = (xz, y)$, Figure~\ref{fig:beta-theta}e], which hosts a narrower ENZ window ($17.2\text{--}19.8\text{ eV}$), $\beta_1$ and $\beta_2$ approach each other at higher energies but do not cross. The imaginary component $\beta_2$ decreases from $0.10$ to $0.075$, while the real part $\beta_1$ rises from negative values to peak at $0.027$. In this channel, $\theta(\omega)$ begins near the loss limit ($\theta \approx 1.55\text{ rad}$) and relaxes down to $1.22\text{ rad}$, remaining above the $\theta = \pi/4$ threshold throughout the operational window.

\subsection{Polariton Confinement, Attenuation, and Thresholds}

\begin{figure}[h!]
    \centering
    \includegraphics[width=0.5\textwidth]{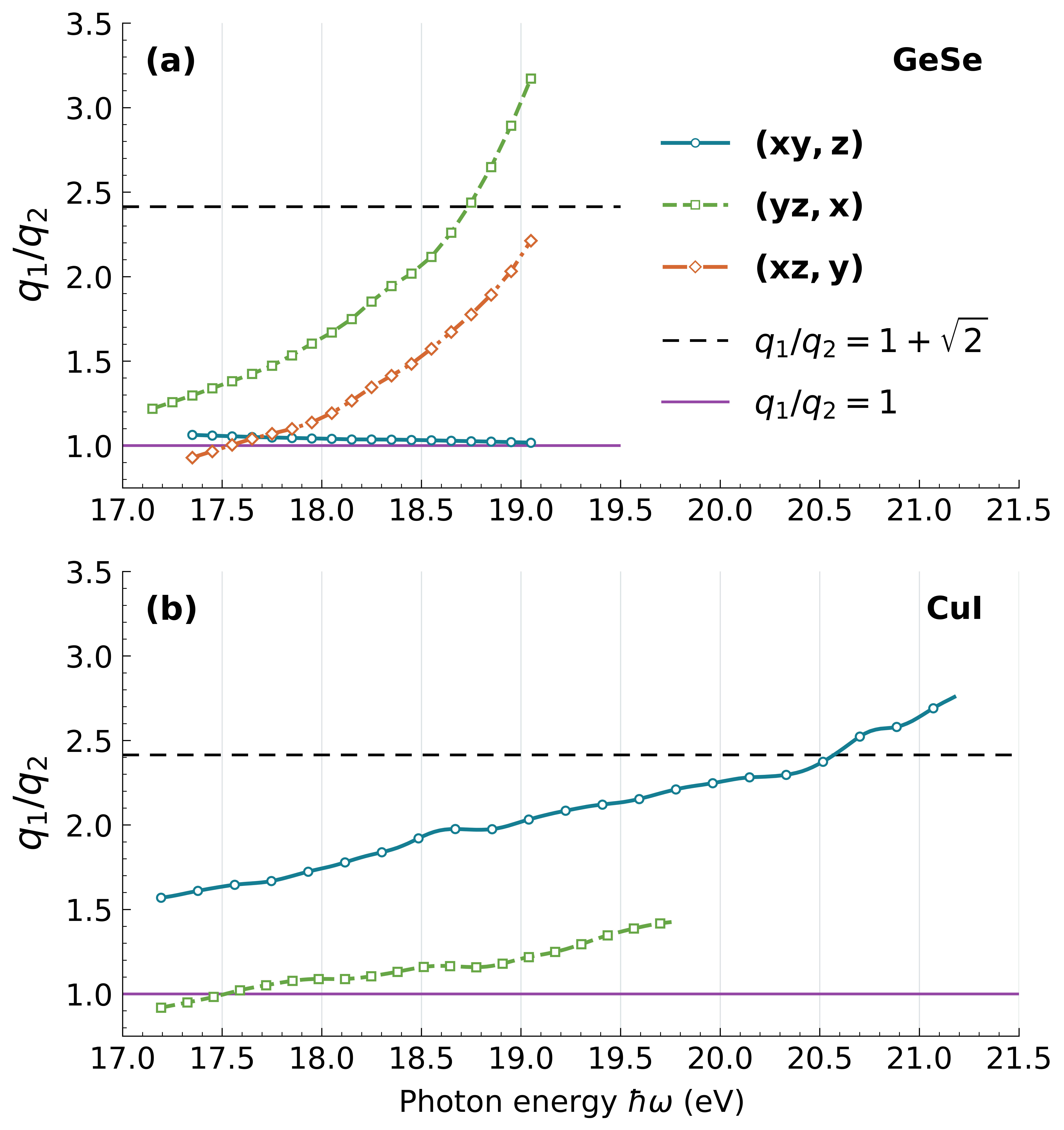}
    \caption{Spectral dispersion of the confinement-to-attenuation ratio $q_1/q_2$ for anisotropic XUV polaritons in (a) GeSe and (b) $\beta$-CuI. The dashed black line marks the universal topological threshold $q_1/q_2 = \sqrt{2} + 1 \approx 2.414$, above which the materials enter the rigidity-dominated regime ($\beta_1 > \beta_2$) supporting extreme radiation concentration and sub-diffractive field enhancement. The solid purple line denotes the loss-dominated baseline ($q_1/q_2 \to 1$) governed by spatial damping ($\beta_2 \gg \beta_1$).}
    \label{fig:phase_space}
\end{figure}

To establish the microscopic criteria governing spatial propagation and energy localization of XUV hyperbolic polaritons, we inspect the spectral dispersion of the confinement-to-attenuation ratio $q_1/q_2$ across the ENZ window of orthorhombic GeSe (Figure~\ref{fig:phase_space}a) and $\beta$-CuI (Figure~\ref{fig:phase_space}b). The macroscopic capacity for XUV field concentration is governed by axis-dependent screening and high-energy plasma dynamics. When an anisotropic orientation maintains standard, isotropic electronic screening above unity, like the anomalous $(yz, x)$ cut in $\beta$-CuI (Figure~\ref{fig:phase_space}b), bound-electron restoring forces override collective plasma responses ($\varepsilon_{\infty,\parallel}, \varepsilon_{\infty,\perp} > 1.1$), anchoring the system near the loss-dominated baseline, where spatial attenuation dominates over sub-diffractive field confinement. A similar suppression occurs along the exfoliation axis of GeSe [$(xy, z)$, Figure~\ref{fig:phase_space}a], where $q_1/q_2$ remains locked near unity across the entire ENZ window.

To translate the $q_1/q_2$ ratio into spatial propagation scales, we use Eq.~\eqref{eq:ratio} to establish a link with the decay length $L_p = 1/(2q_2)$ and the compressed polariton wavelength $\lambda_p = 2\pi/q_1$. This connection allows mapping polariton attenuation across distinct electrodynamic regimes. Near the lower boundary where damping dominates ($q_1/q_2 \to 1$, $\theta = \pi/2$), the decay length is severely damped, causing substantial attenuation of polariton intensity within less than 10\% of a single compressed wavelength: $L_p = \lambda_p / (4\pi) \approx 0.08 \, \lambda_p$. At the critical balance where wave dispersion equals dissipation ($\beta_1 = \beta_2$ and $\theta = \pi/4$, leading to $q_1/q_2 = 1 + \sqrt{2} \approx 2.414$), spatial propagation expands to $L_p = 2.414 \, \lambda_p / (4\pi) \approx 0.192 \, \lambda_p$, allowing the mode to persist over nearly one-fifth of its compressed wavelength. Finally, in the rigidity-dominated regime, the ratio reaches $L_p / \lambda_p \approx 0.22$ along the natural stacking direction of $\beta$-CuI ($q_1/q_2 = 2.76$, Figure~\ref{fig:phase_space}b) and peaks at $L_p / \lambda_p \approx 0.25$ along the optimal $(yz, x)$ channel of $\mathrm{GeSe}$ ($q_1/q_2 = 3.18$, Figure~\ref{fig:phase_space}a), enabling localized mode propagation across a quarter of the polariton wavelength.

Across all investigated directions of both crystals, the spatial ratio remains locked within $L_p / \lambda_p \in [0.10, 0.25]$. Using as upper-bound references the wavelengths associated with the values of $q_1$ in vacuo ($\lambda_p \leq \lambda_0 \in [65.1, 72.3]$~nm) delivers absolute decay lengths of $L_p \sim 6.6$--17.1~nm in GeSe. For $\beta$-CuI, $\lambda_p \leq \lambda_0 \in [58.5, 72.1]$~nm leads to $L_p \sim 8.4$--14.8~nm. These results demonstrate that bulk XUV hyperbolic plasmon-polaritons do not function as long-range guided waves as in the infrared-to-visible regime~\cite{barn+03nat}, acting instead as atomic-scale near-field energy concentrators capable of extreme sub-diffraction radiation harvesting.

\subsection{High-Frequency Background Permittivity}

\begin{figure}[h!]
    \centering
    \includegraphics[width=0.5\textwidth]{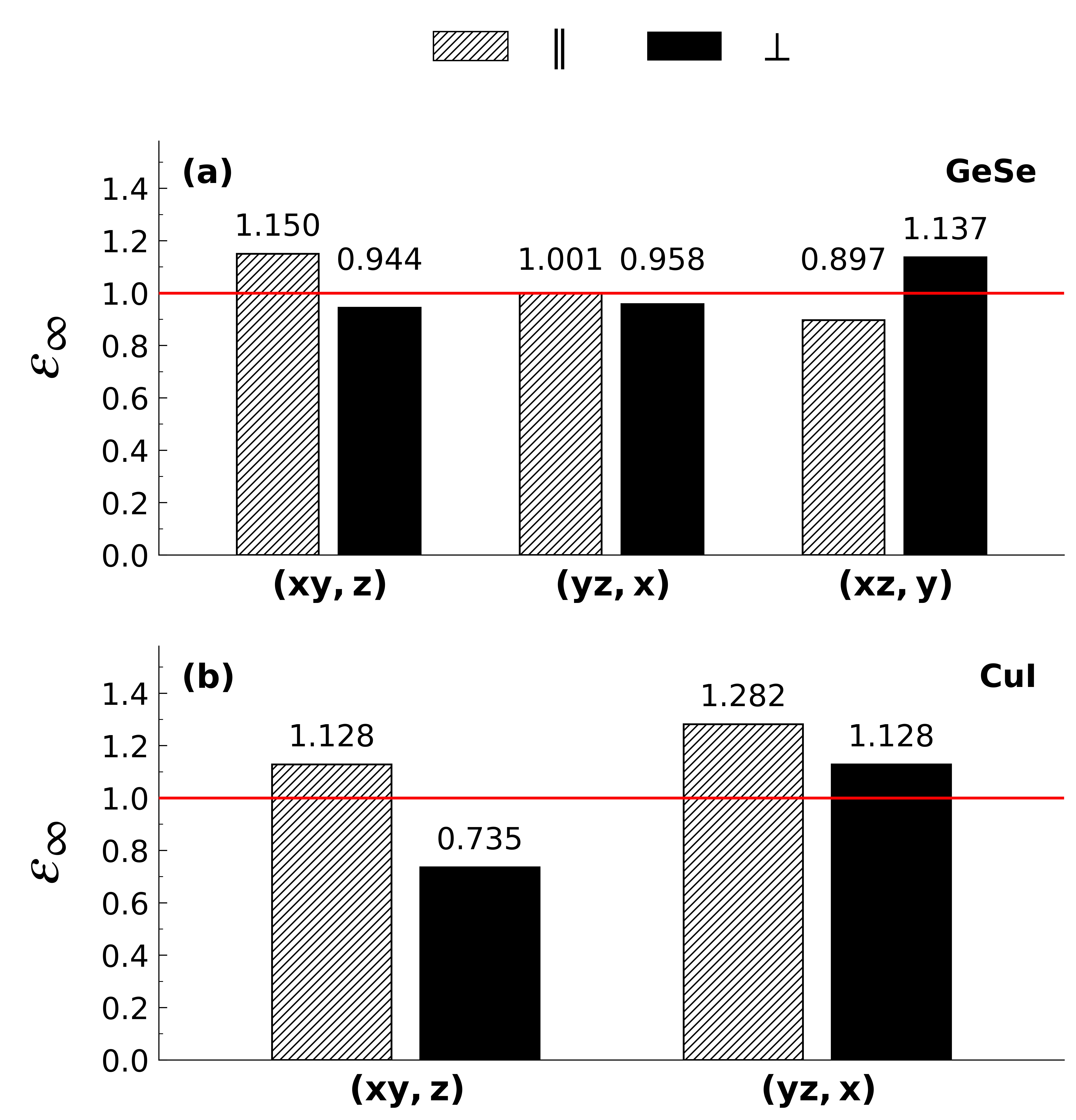}
    \caption{High-frequency background permittivity components ($\varepsilon_\infty$) along the principal crystallographic channels of (a) GeSe and (b) $\beta$-CuI. The horizontal red bar line marks the $\varepsilon_\infty = 1.0$ baseline in vacuo.}
    \label{fig:epsilon}
\end{figure}

To establish the microscopic physical origin underlying the electrodynamic regimes defined by $\beta(\omega)$, $\theta(\omega)$, and $q_1/q_2$, we finally examine the high-frequency components of background permittivity extracted from our generalized LST framework [Eq.~\eqref{eq:epsilon_infty}] across the principal crystallographic cuts of GeSe and $\beta$-CuI (Figure~\ref{fig:epsilon}). In classical polariton models, $\varepsilon_\infty$ represents a static, isotropic background screening factor greater than unity ($\varepsilon_\infty > 1$)~\cite{novo-hech12book}. On the other hand, at XUV frequencies near the bulk plasma frequency, $\varepsilon_\infty$ captures the high-energy valence-electron screening that competes against collective density oscillations. When $\varepsilon_\infty$ drops below the vacuum baseline ($\varepsilon_\infty < 1$), the background becomes optically underdense, suppressing bound-electron restoring forces and allowing collective plasmonic responses to dominate.

For orthorhombic GeSe (Figure~\ref{fig:epsilon}a), high-energy electronic screening displays strong directional asymmetry across its three principal directions. Along the natural exfoliation orientation $(xy, z)$, the in-plane component maintains standard isotropic screening, whereas the out-of-plane component drops below the vacuum threshold. Along the $(yz, x)$ cut, the in-plane background matches vacuum, while the out-of-plane screening remains sub-unity. Finally, along the $(xz, y)$ channel, the trends reverse: the in-plane background becomes sub-unitary, while the perpendicular component exhibits conventional screening. This anisotropic splitting demonstrates that high-energy valence-electron inertia operates selectively along specific bonding networks while being suppressed along orthogonal projections, driving the direction-dependent polaritonic performance of GeSe.

Layered $\beta$-CuI exhibits an even more pronounced electrodynamic contrast between its crystallographic channels (Figure~\ref{fig:epsilon}b). Along the natural stacking direction $(xy, z)$, the material undergoes a giant electrodynamic bifurcation: the in-plane component remains well above the vacuum threshold, while the out-of-plane component drops deeply into the sub-unity regime. This strong reduction in out-of-plane electronic screening suppresses bound-state restoring forces, unlocking a broad operational ENZ window ($\Delta E_{\text{ENZ}} \approx 1.33$~eV) and driving the confinement-to-attenuation ratio well past the universal topological threshold ($q_1/q_2 > 2.414$). In sharp contrast, along the in-plane anomalous cut [$(yz, x)$, Figure~\ref{fig:epsilon}b], both background permittivity components remain larger than unity. In this orientation, bound-electron polarization dominates over collective plasma responses, providing sufficient electronic screening to maintain standard dielectric behavior. This behavior explains why $\beta$-CuI is anchored near the loss-dominated baseline ($q_1/q_2 < 1.42$) along its in-plane channels, confirming that sub-unity background bifurcation serves as the primary microscopic criterion for harvesting high-capacity XUV hyperbolic polaritons in layered materials.

\section{Summary and Conclusions}
In summary, we have introduced a generalized LST framework to uncover and quantify ENZ hyperbolicity in bulk anisotropic semiconductors across the XUV spectral regime (15--25~eV). Using a Drude-pass filter to eliminate non-plasmonic interband background crossings and linearizing the permittivity tensor near collective plasma resonances, our analytical model establishes a transparent, predictive bridge between microscopic \textit{ab initio} electronic structure and macroscopic near-field electrodynamics.  Through a comparative first-principles investigation of orthorhombic GeSe and layered $\beta$-CuI, we identified a fundamental performance bifurcation governed by the interplay between crystal symmetry and electronic screening. While orthorhombic GeSe acts as an ultra-sharp reactive screen constrained by narrow ENZ directional splitting of approximately 0.14~eV, $\beta$-CuI emerges as a high-efficiency XUV hyperbolic crystal featuring a giant operational bandwidth of over 1.3~eV. 

From this comparative analysis, we establish key design rules and physical insights for XUV nanophotonics. First, we demonstrate that the integrated hyperbolic capacity scales quadratically with the ENZ directional splitting, suggesting that engineering wide directional ENZ root splitting via asymmetric screening is significantly more effective for polaritonic performance than minimizing local damping rates. Second, we microscopically prove that sub-unity background screening is an essential prerequisite for unlocking broadband XUV hyperbolicity. In $\beta$-CuI, strong out-of-plane screening reduction suppresses bound-state restoring forces and enables collective plasma oscillations to dominate. Third, by tracking the complex control parameter $\beta = \beta_1 + i\beta_2$ and its polar phase $\theta(\omega) = \arctan(\beta_2/\beta_1)$, we establish a universal topological boundary at $q_1/q_2 = 1 + \sqrt{2} \approx 2.414$ ($\theta = \pi/4$), marking the transition into a momentum-confined polaritonic regime. Linking $q_1/q_2$ to spatial decay scales demonstrates that XUV hyperbolic polaritons are strictly bounded within sub-20-nm scales in both materials, despite the different hyperbolic performance and ENZ window widths. This result proves that natural XUV hyperbolic crystals function as atomic-scale near-field energy concentrators capable of extreme sub-diffraction radiation harvesting rather than long-range propagating guided waves typical of the sub-visible regime. By providing a quantitative, predictive framework that translates reliable first-principles predictions into physically meaningful electrodynamics descriptors, this work opens new avenues for attosecond near-field optics, extreme-resolution photolithography, and XUV quantum nanophotonics across the high-energy spectral void.

Looking ahead, connecting bonding coordination, crystal symmetry, and high-energy electronic screening will be essential for identifying promising candidates across various anisotropic material families. Furthermore, bridging microscopic LST descriptors with macroscopic near-field electrodynamic solvers promises to accelerate the rational discovery of natural XUV polaritonic media for extreme sub-diffraction radiation harvesting.

\begin{acknowledgement}
We acknowledge fruitful discussions with Friedhelm Beschstedt and Surender Kumar. Computational resources were provided by the Computing Center of the Friedrich-Schiller-Universit\"at Jena (supercomputers ARA and DRACO).

\end{acknowledgement}

\begin{suppinfo}
Additional details and derivations within the generalized LST model are provided in the Supporting Information.
\end{suppinfo}

\section*{Data Availability Statement}
The data underlying this study are openly available in a Zenodo repository at DOI 10.5281/zenodo.24971517
\providecommand{\latin}[1]{#1}
\makeatletter
\providecommand{\doi}
  {\begingroup\let\do\@makeother\dospecials
  \catcode`\{=1 \catcode`\}=2 \doi@aux}
\providecommand{\doi@aux}[1]{\endgroup\texttt{#1}}
\makeatother
\providecommand*\mcitethebibliography{\thebibliography}
\csname @ifundefined\endcsname{endmcitethebibliography}  {\let\endmcitethebibliography\endthebibliography}{}

\newpage
\pgfmathtruncatemacro{\totalpages}{\the\pdflastximagepages - 1}
\foreach \x in {1,...,\the\pdflastximagepages} {
    

\section*{Supplementary material}

# SUPPORTING INFORMATION

# Harvesting Epsilon-Near-Zero Hyperbolicity of Anisotropic Crystals at Extreme Ultraviolet Frequencies


Domenico Corona,[1,2] Michael Seifert,[1,3,2] and Caterina Cocchi[1,4]

[1] *Institut für Festkörpertheorie und -Optik, Friedrich-Schiller-Universität Jena, 07743 Jena, Germany*

[2] *European Theoretical Spectroscopy Facility (ETSF)*

[3] *Institut für Anorganische und Analytische Chemie, Friedrich-Schiller-Universität Jena, 07743 Jena*

[4] *Abbe Center of Photonics, Friedrich-Schiller-Universität Jena, 07745 Jena, Germany*


## CONTENTS

# ANALYTICAL DERIVATIONS OF THE EFFECTIVE VALENCE-PLASMON DAMPING AND INTEGRATED HYPERBOLIC CAPACITY

## S1. Quasi-Normal Mode Pole Matching and Effective Spectral Damping

To connect the imaginary component of the *ab initio* dielectric tensor near an epsilon-near-zero (ENZ) transition ($\omega \approx \omega_{\mathrm{ENZ},i}$, where $i \in \{\parallel, \perp\}$) to a physical valence-plasmon damping rate, we expand the complex permittivity $\varepsilon_{ii}(\omega) = \varepsilon_{1,ii}(\omega) + i\varepsilon_{2,ii}(\omega)$ to first order around $\omega_{\mathrm{ENZ},i}$. Enforcing the ENZ root condition $\varepsilon_{1,ii}(\omega_{\mathrm{ENZ},i}) = 0$ and retaining the locally constant dissipative background $\varepsilon_{2,ii}(\omega) \approx \varepsilon_{2,ii}(\omega_{\mathrm{ENZ},i})$ yields:

$$\varepsilon_{ii}(\omega) \approx s_i(\omega - \omega_{\mathrm{ENZ},i}) + i\,\varepsilon_{2,ii}(\omega_{\mathrm{ENZ},i}), \tag{S1}$$

where $s_i \equiv \left(d\varepsilon_{1,ii}/d\omega\right)_{\omega_{\mathrm{ENZ},i}} > 0$ denotes the directional spectral slope isolated by the Drude-pass filter. Factoring out the spectral stiffness $s_i$ casts Eq. (S1) into standard quasi-normal mode pole form:

$$\varepsilon_{ii}(\omega) \approx s_i \left[ (\omega - \omega_{\mathrm{ENZ},i}) + i\,\frac{\varepsilon_{2,ii}(\omega_{\mathrm{ENZ},i})}{s_i} \right]. \tag{S2}$$

Comparing the imaginary offset in Eq. (S2) with the canonical Lorentzian quasi-normal mode lineshape $(\omega - \omega_{\mathrm{ENZ},i}) + i(\gamma_i/2)$, where $\gamma_i$ is the full-width at half-maximum (FWHM) spectral linewidth, directly identifies the FWHM damping rate:

$$\gamma_i = \frac{2\,\varepsilon_{2,ii}(\omega_{\mathrm{ENZ},i})}{s_i}. \tag{S3}$$

Defining the effective half-width at half-maximum (HWHM) damping parameter as $\gamma_{\mathrm{eff},i} \equiv \gamma_i/2$ yields Eq. (10) of the main text:

$$\gamma_{\mathrm{eff},i} = \frac{\varepsilon_{2,ii}(\omega_{\mathrm{ENZ},i})}{s_i}. \tag{S4}$$

## S2. Peak Contrast and Closed-Form Integration of $\mathcal{I}_{\mathrm{hyper}}$

Within the hyperbolic spectral window $\Omega_{\mathrm{hyper}} = [\omega_{\mathrm{ENZ},\parallel}, \omega_{\mathrm{ENZ},\perp}]$ (assuming without loss of generality that $\omega_{\mathrm{ENZ},\parallel} < \omega_{\mathrm{ENZ},\perp}$, with bandwidth $\Delta\omega_{\mathrm{ENZ}} = \omega_{\mathrm{ENZ},\perp} - \omega_{\mathrm{ENZ},\parallel} > 0$), the two real permittivity components carry opposite signs: $\varepsilon_{1,\parallel}(\omega) \approx s_{\parallel}(\omega - \omega_{\mathrm{ENZ},\parallel}) \geq 0$ and $\varepsilon_{1,\perp}(\omega) \approx s_{\perp}(\omega - \omega_{\mathrm{ENZ},\perp}) \leq 0$. Consequently, the numerator of the Anisotropic Figure

of Merit, $\mathcal{A}_{\text{FOM}}(\omega) = |\varepsilon_{1,\parallel}(\omega) - \varepsilon_{1,\perp}(\omega)|/[\varepsilon_{2,\parallel}(\omega) + \varepsilon_{2,\perp}(\omega)]$, reduces to the positive sum of magnitudes across $\Omega_{\text{hyper}}$:

$$\left|\varepsilon_{1,\parallel}(\omega) - \varepsilon_{1,\perp}(\omega)\right| = s_{\parallel}(\omega - \omega_{\text{ENZ},\parallel}) - s_{\perp}(\omega - \omega_{\text{ENZ},\perp}). \tag{S5}$$

Using Eq. (S4), the dissipative denominator across the narrow XUV hyperbolic band is expressed in terms of the directional slopes and effective HWHM damping rates as:

$$\varepsilon_{2,\parallel}(\omega) + \varepsilon_{2,\perp}(\omega) \approx s_{\parallel}\gamma_{\text{eff},\parallel} + s_{\perp}\gamma_{\text{eff},\perp}. \tag{S6}$$

Evaluating $\mathcal{A}_{\text{FOM}}(\omega)$ at the resonant band edge ($\omega = \omega_{\text{ENZ},\perp}$) where $\varepsilon_{1,\perp} = 0$ and $|\varepsilon_{1,\parallel}| \approx s_{\parallel}\Delta\omega_{\text{ENZ}}$ yields the characteristic peak scaling relation implemented in code and quoted in Eq. (12) of the main text:

$$\mathcal{A}_{\text{FOM}}^{\text{max}} \approx \frac{\Delta\omega_{\text{ENZ}}}{\gamma_{\text{eff}}} = \frac{2 \cdot \Delta\omega_{\text{ENZ}}}{\gamma_{\perp}}, \tag{S7}$$

where $\gamma_{\perp} = 2\text{Im}[\varepsilon_{\perp}(\omega_{\text{ENZ},\perp})]/s_{\perp}$ is the full-width at half-maximum (FWHM) spectral linewidth and $\gamma_{\text{eff}} = \gamma_{\perp}/2$ is the effective HWHM damping rate.

To obtain the Integrated Hyperbolic Capacity $\mathcal{I}_{\text{hyper}} \equiv \int_{\Omega_{\text{hyper}}} \mathcal{A}_{\text{FOM}}(\omega)\, d\omega$, we substitute Eqs. (S5) and (S6) into the spectral integral and introduce the detuning variable $\bar{\omega} = \omega - \omega_{\text{ENZ},\parallel} \in [0, \Delta\omega_{\text{ENZ}}]$, such that $\omega - \omega_{\text{ENZ},\perp} = \bar{\omega} - \Delta\omega_{\text{ENZ}}$:

$$\begin{aligned}
\mathcal{I}_{\text{hyper}} &= \frac{1}{s_{\parallel}\gamma_{\text{eff},\parallel} + s_{\perp}\gamma_{\text{eff},\perp}} \int_0^{\Delta\omega_{\text{ENZ}}} \left[s_{\parallel}\bar{\omega} - s_{\perp}(\bar{\omega} - \Delta\omega_{\text{ENZ}})\right] d\bar{\omega} \\
&= \frac{1}{s_{\parallel}\gamma_{\text{eff},\parallel} + s_{\perp}\gamma_{\text{eff},\perp}} \int_0^{\Delta\omega_{\text{ENZ}}} \left[(s_{\parallel} - s_{\perp})\bar{\omega} + s_{\perp}\Delta\omega_{\text{ENZ}}\right] d\bar{\omega}.
\end{aligned} \tag{S8}$$

Carrying out the elementary polynomial integration over $\bar{\omega}$ yields:

$$\begin{aligned}
\mathcal{I}_{\text{hyper}} &= \frac{1}{s_{\parallel}\gamma_{\text{eff},\parallel} + s_{\perp}\gamma_{\text{eff},\perp}} \left[\frac{1}{2}(s_{\parallel} - s_{\perp})(\Delta\omega_{\text{ENZ}})^2 + s_{\perp}(\Delta\omega_{\text{ENZ}})^2\right] \\
&= \frac{(s_{\parallel} + s_{\perp})\,(\Delta\omega_{\text{ENZ}})^2}{2\,(s_{\parallel}\gamma_{\text{eff},\parallel} + s_{\perp}\gamma_{\text{eff},\perp})}.
\end{aligned} \tag{S9}$$

Substituting the definition of $\Gamma_{\text{eff}}^{\text{weighted}}$ into Eq. (S9) directly recovers Eq. (14) of the main text:

$$\mathcal{I}_{\text{hyper}} = \frac{1}{2}\frac{(\Delta\omega_{\text{ENZ}})^2}{\Gamma_{\text{eff}}^{\text{weighted}}}. \tag{S10}$$

Finally, invoking the generalized XUV Lyddane–Sachs–Teller relation, $\Lambda = s_{\parallel}/s_{\perp} = (\varepsilon_{\infty,\parallel}/\varepsilon_{\infty,\perp})(\omega_{\text{ENZ},\perp}/\omega_{\text{ENZ},\parallel})$, allows the directional root ratio to be written as $\omega_{\text{ENZ},\perp}/\omega_{\text{ENZ},\parallel} =$

$\Lambda(\varepsilon_{\infty,\perp}/\varepsilon_{\infty,\parallel})$. Consequently, the ENZ splitting takes the form

$$\Delta\omega_{\mathrm{ENZ}} = \left|\omega_{\mathrm{ENZ},\parallel} - \omega_{\mathrm{ENZ},\perp}\right| = \omega_{\mathrm{ENZ},\parallel} \left|1 - \Lambda \frac{\varepsilon_{\infty,\perp}}{\varepsilon_{\infty,\parallel}}\right|, \tag{S11}$$

which upon insertion into Eq. (S10) yields the closed-form crystal-parameter expression in Eq. (15) of the main text:

$$\mathcal{I}_{\mathrm{hyper}} = \frac{\omega_{\mathrm{ENZ},\parallel}^{2}}{2\,\Gamma_{\mathrm{eff}}^{\mathrm{weighted}}} \left|1 - \Lambda \frac{\varepsilon_{\infty,\perp}}{\varepsilon_{\infty,\parallel}}\right|^{2}. \tag{S12}$$

# TOC Graphic

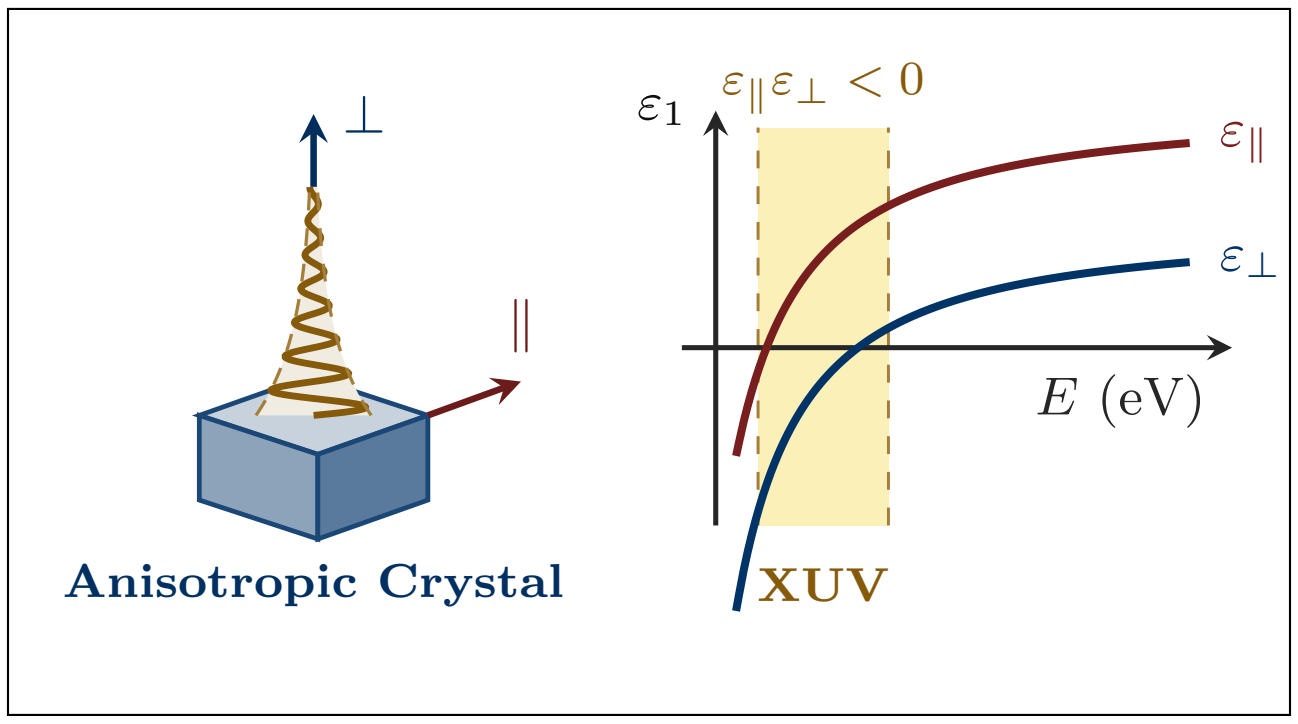

$\perp$
$\parallel$
Anisotropic Crystal
$\varepsilon_1$
$\varepsilon_{\parallel}\varepsilon_{\perp} < 0$
$\varepsilon_{\parallel}$
$\varepsilon_{\perp}$
$E$ (eV)
XUV


}
\end{document}